\documentclass[
  reprint,
  raggedbottom,
  superscriptaddress,
  nofootinbib,
  amsmath,amssymb,
  aps,
  prapplied,
  floatfix,
]{revtex4-2}

\usepackage{graphicx}
\usepackage{xcolor}
\usepackage{dcolumn}
\usepackage{bm}
\usepackage{comment}
\usepackage{wrapfig}
\usepackage{natbib}
\usepackage{multirow}
\usepackage{makecell}
\usepackage{placeins}
\usepackage{units}
\usepackage{url}

\usepackage[colorlinks]{hyperref}
\hypersetup{%
	plainpages=true,
	breaklinks=true, 
	hypertexnames=false,
	pageanchor=true,
	colorlinks=true,
	linkcolor={blue},
	citecolor={red},
	urlcolor={blue},
	anchorcolor={black}
}

\makeatletter
\def\selectlanguage#1{}
\makeatother

\newif\ifoverleafpreview
\overleafpreviewtrue

\begin{document}

\title{Three-Wave-Mixing Kinetic-Inductance Traveling-Wave Parametric Amplifier with Integrated Diplexers and Bias Tees}

\author{Linus Hektor}
\thanks{anlinus@chalmers.se}
\author{Thomas Descamps}
\author{Vittorio Buccheri}
\author{Robert Rehammar}
\affiliation{Department of Microtechnology and Nanoscience, Chalmers University of Technology, 412 96 Gothenburg, Sweden}

\author{Andrea Giachero}
\affiliation{Department of Physics, University of Milano-Bicocca, I-20126 Milano-Bicocca (MI), Italy}
\affiliation{INFN Milano-Bicocca, I-20126 Milano-Bicocca (MI), Italy}
\affiliation{Bicocca Quantum Technologies (BiQuTe) Centre, I-20126 Milano-Bicocca (MI), Italy}

\author{Simone Gasparinetti}
\thanks{simoneg@chalmers.se, https://202q-lab.se}
\affiliation{Department of Microtechnology and Nanoscience, Chalmers University of Technology, 412 96 Gothenburg, Sweden}

\begin{abstract}
Kinetic-inductance traveling-wave parametric amplifiers (KI-TWPAs) enable broadband, near-quantum-limited amplification of microwave signals.
However, three-wave-mixing operation requires a strong pump tone and an additional dc bias, typically combined with the signal using off-chip diplexers and bias tees, limiting performance and scalability. Here, we demonstrate a three-wave-mixing KI-TWPA based on a dispersion-engineered artificial transmission line with fully integrated on-chip diplexers and bias tees.
Using calibrated on-chip scattering-parameter measurements at 4~K, we independently characterize the circuit components and transmission-line properties, extracting key material parameters and separating the device response from the surrounding cryogenic measurement chain. At 10~mK and an estimated input pump power of $-47.5$~dBm, we measure a mean true gain of 13.4~dB over a 1.63~GHz bandwidth and a mean signal-to-noise ratio improvement of 6.1~dB across the same band. A qubit-based power calibration yields an added noise of $1.3 \pm 0.1$ photons near 5.5~GHz. Our analysis identifies two-level-system-dominated dielectric loss as the primary limitation to the performance of our device. These results demonstrate an integrated KI-TWPA architecture and highlight the value of calibrated component-level characterization for the development of superconducting traveling-wave amplifiers.

\end{abstract}

\maketitle

\section{Introduction}

Near-quantum-limited microwave amplifiers are essential components in the measurement chains of superconducting quantum devices, where they enable high-fidelity readout of weak microwave signals approaching the single-photon level. Such amplifiers play a central role in applications including qubit readout, quantum sensing, and the detection of weak microwave fields~\cite{clerk_introduction_2010, devoret_superconducting_2013}. Parametric amplifiers based on Josephson junctions and thin-film kinetic inductance have demonstrated added noise approaching the standard quantum limit~\cite{caves_quantum_1982, castellanos-beltran_amplification_2008, kaufman_josephson_2023, frasca_three-wave-mixing_2024, hung_broadband_2025}. Conventional implementations are typically based on resonant structures, which provide strong parametric interactions but inherently constrain the amplification bandwidth. Traveling-wave parametric amplifiers (TWPAs) instead exploit parametric nonlinearities distributed along a transmission line, enabling substantially larger instantaneous bandwidths~\cite{aumentado_superconducting_2020}, often spanning multiple gigahertz. This bandwidth makes TWPAs attractive for frequency-multiplexed qubit readout, large detector arrays, and scalable quantum computing architectures.

TWPAs are commonly realized using either Josephson-junction-based nonlinear transmission lines~\cite{macklin_nearquantum-limited_2015, white_traveling_2015, roy_broadband_2015, planat_photonic-crystal_2020, fadavi_roudsari_three-wave_2023, gaydamachenko_rf-squid-based_2025, wangHighEfficiencyLowLossFloquetmode2025, chang_josephson_2025} or high-kinetic-inductance superconducting films~\cite{ho_eom_wideband_2012, bockstiegel_development_2014, vissers_low-noise_2016, malnou_three-wave_2021, frasca_three-wave-mixing_2024, howeCompactSuperconductingKinetic2025}.
Despite recent improvements in the power handling of Josephson-junction TWPAs (JJ-TWPAs)~\cite{gaydamachenko_rf-squid-based_2025}, kinetic-inductance TWPAs (KI-TWPAs) still offer substantially higher power handling~\cite{vissers_low-noise_2016, malnou_three-wave_2021}. In addition, the critical temperatures of superconducting thin films of niobium-based nitrides used in KI-TWPAs enable operation at 4~K~\cite{malnou_performance_2022}, whereas Al-based JJ-TWPAs are constrained to operate at the 10~mK stage of a dilution cryostat, with limited space and cooling power. KI-TWPAs can therefore be operated at higher temperatures and with reduced magnetic-shielding requirements~\cite{janssen_magnetic-field_2025, boutan_operation_2026} compared with JJ-TWPAs, while maintaining noise performance close to the quantum limit. Combined with their ultra-low static power dissipation~\cite{malnou_performance_2022}, these properties make KI-TWPAs an attractive alternative to semiconductor high-electron-mobility-transistor amplifiers in large-scale quantum processing systems. Nevertheless, reducing the power consumption of semiconductor amplifiers remains an active area of research~\cite{zeng_sub-mw_2024, zeng_pulsed_2025}.

Operating a KI-TWPA, however, generally requires strong pump tones and external bias circuitry for pump and dc injection, depending on the nonlinear process exploited for amplification. The presence of strong pump tones introduces additional experimental complexity, including off-chip diplexers or directional couplers, filters, isolators, and bias tees. These components increase the overall footprint and wiring overhead of the device, and can limit the scalability of such amplifiers in quantum processor architectures. Moreover, insufficient spectral isolation between pump and signal bands may allow pump leakage toward the device under test or subsequent amplification stages, potentially degrading qubit coherence and necessitating additional filtering or isolation. Consequently, there is strong interest in integrating passive components on chip~\cite{renberg_nilsson_peripheral_2024, howeCompactSuperconductingKinetic2025, kedziora_reflectionless_2026, denney_traveling-wave_2026} to improve TWPA performance and to reduce footprint and operating complexity.

Here we report what is, to our knowledge, the first demonstration of three-wave-mixing (3WM) gain in a KI-TWPA with on-chip diplexers and bias tees. The high critical temperature of the niobium titanium nitride (NbTiN) film allows us to independently characterize the individual circuit components at 4~K. Using calibrated S-parameter measurements with ground-signal-ground probes, we place the reference planes directly at the chip interface. This approach allows material parameters, artificial-transmission-line properties, and the response of integrated passive components to be determined independently of the surrounding cryogenic measurement chain. At millikelvin temperatures, our TWPA prototype achieves a mean true gain of 13.4~dB over a 1.63~GHz bandwidth and a mean signal-to-noise ratio (SNR) improvement of 6.1~dB across that band. A qubit-based power calibration gives an added noise of $1.3\pm0.1$ photons near 5.5~GHz, approximately in the middle of the TWPA amplification band. We identify power-dependent dielectric losses as the primary factor limiting the prototype's performance. By linking the circuit parameters measured at 4~K to the performance of the complete amplifier, this work supports the development of compact, integrated kinetic-inductance amplifiers and of the material stacks required for scalable superconducting readout electronics.

\section{Device design}
\label{sec:device}

\begin{figure}[tp] 
    \centering
    \includegraphics[width=\columnwidth]{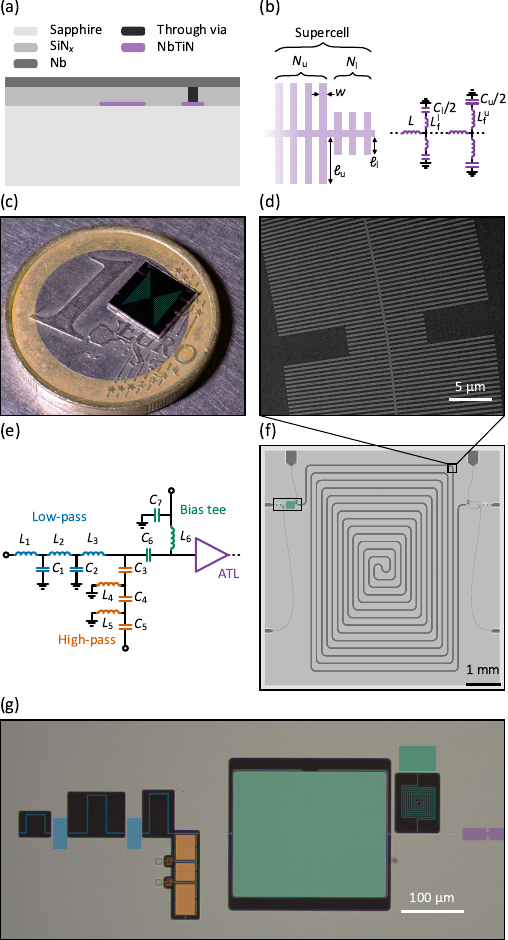}
    \caption{\textbf{Device overview and integration of the bias network.} (a) Schematic cross-section of the material stack (not to scale). (b) Top view of the artificial transmission line (ATL, left) and equivalent circuit of a loaded and an unloaded cell (right). Each supercell contains $N_\mathrm{u}$ unloaded cells with fingers of length $\ell_\mathrm{u}$ and $N_\mathrm{l}$ loaded cells with fingers of length $\ell_\mathrm{l}$. The center line and all fingers have width $w$. Each cell has a series inductance $L$ and, per finger, a finger inductance $L_\mathrm{f}^\mathrm{u,l}$ in series with $C_\mathrm{u,l}/2$ to ground. (c) 7~mm $\times$ 7~mm TWPA chip on a 1-euro coin (diameter 23.25~mm). (d) Scanning electron micrograph of the NbTiN transmission line, with center conductor and fingers approximately $250~\mathrm{nm}$ wide. (e) Circuit diagram of the left diplexer and bias tee. The right one is mirrored. (f) Chip layout: Nb (mid gray), Nb removed (light gray), and NbTiN (dark gray). Squares mark the fields of view of (d) (not to scale) and (g). (g) Optical micrograph of the left diplexer and bias tee. Colors in (e)--(g) mark the low-pass filter (blue), the high-pass filter (orange), the bias tee (green), and the ATL (purple).}
    \label{fig1:device}
\end{figure}

We fabricate our TWPA device using a material stack comprising a sapphire substrate, a 12-nm-thick NbTiN film forming transmission lines and lumped inductors, a 120-nm-thick silicon nitride (SiN$_x$) dielectric, and a 180-nm-thick Nb ground plane on top [Fig.~\ref{fig1:device}(a)]. Niobium vias through the SiN$_x$ connect the two superconducting metal layers (see Appendix~\ref{app:fabrication} for fabrication details). 

Our TWPA architecture combines a stub-loaded, nonlinear artificial transmission line (ATL) with on-chip diplexers and bias tees. We implement the stub-loaded ATL~\cite{chaudhuri_broadband_2017,malnou_three-wave_2021} as an inverted microstrip~\cite{shu_nonlinearity_2021,giachero_kinetic_2024,howeCompactSuperconductingKinetic2025,howeKineticInductanceTraveling2025} [see sketch of the side view in Fig.~\ref{fig1:device}(a) and top view in Fig.~\ref{fig1:device}(b)]. Each unit cell of length $a = 500$~nm consists of a center line that provides a series inductance $L$ and two capacitor fingers of length $\ell$ that form a capacitance $C$ to ground. The center line and the fingers have the same width $w = 250$~nm. The resulting unit-cell impedance and phase velocity are $Z_\mathrm{cell} \simeq \sqrt{L/C}$ and $v_p \simeq a/\sqrt{LC}$, respectively. We keep $w$ fixed in all cells and tune $\ell$, which changes $C$, to reach a desired impedance. To engineer the dispersion, the line consists of $N_\mathrm{sc}$ repeating supercells. Each supercell, the period of the impedance modulation, comprises $N_\mathrm{u}$ unloaded cells with long fingers ($Z_\mathrm{u} \approx 50~\Omega$), followed by $N_\mathrm{l}$ loaded cells with short fingers ($Z_\mathrm{l} \approx 80~\Omega$). The periodic impedance modulation opens a stopband and modifies the dispersion near its edges~\cite{ho_eom_wideband_2012}, enabling 3WM phase matching for a pump above the upper stopband edge when the line is simultaneously biased with a dc current~\cite{malnou_three-wave_2021}. The full amplifier occupies a 7~mm $\times$ 7~mm chip [Fig.~\ref{fig1:device}(c)]. The scanning electron micrograph [Fig.~\ref{fig1:device}(d)] shows a section of the ATL.  

The diplexers [Fig.~\ref{fig1:device}(e)] route the signal and pump through separate low-pass and high-pass branches, while the bias tees supply the dc current required for 3WM operation. Both are lumped-element circuits comprising NbTiN inductors and parallel-plate capacitors with a SiN$_x$ dielectric sandwiched between NbTiN and Nb plates. The Nb ground plane is removed above the inductors to reduce parasitic capacitance. Each series capacitor in the high-pass filter is implemented as two capacitors connected in series through a shared top plate. In the layout [Fig.~\ref{fig1:device}(f)], the 145-mm-long ATL is wound into a spiral between the two bias networks at the chip edges, and the optical micrograph [Fig.~\ref{fig1:device}(g)] shows the left diplexer and bias tee.

\section{On-chip characterization at 4~K}
\label{sec:onchip}

We characterize the material stack and circuit building blocks using calibrated on-chip measurements at 4~K. We first extract the material parameters, which provide inputs to electromagnetic (EM) simulations. We perform these simulations with the planar method-of-moments solver Sonnet~\cite{sonnet, rautio_electromagnetic_1987}, in which the NbTiN film is a sheet with kinetic inductance $L_k^\square$ and the SiN$_x$ a dielectric layer with relative permittivity $\varepsilon_r$. We then characterize the filters and dc block of the integrated bias network. Finally, we use uniform and periodically loaded transmission lines to test the circuit model and its prediction of the phase-matching condition.

\subsection{Material parameters} 
\label{sec:materials}

\begin{figure}[t] 
    \centering
    \includegraphics[width=\columnwidth]{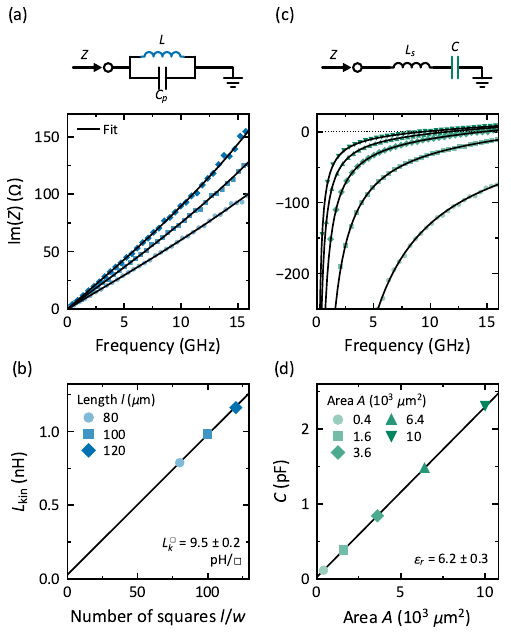}
    \caption{\textbf{Calibrated on-chip characterization at 4~K and material parameters.} The circuits above (a) and (c) are the equivalent circuit models of the inductor and capacitor test structures, with input impedance $Z$. (a) Imaginary part of the input impedance of shunt inductors of three lengths $l$ (width 1~$\mu$m), measured with the reference planes at the probe tips. Symbols are measured data (every ninth frequency point) for one representative device of each length, and black lines are fits to an inductance $L$ shunted by a parasitic capacitance $C_p$, $\mathrm{Im}(Z)=\omega L/(1-\omega^2 L C_p)$. (b) Kinetic inductance $L_\mathrm{kin}=L-L_\mathrm{geo}$ against the number of squares $l/w$. Each symbol is the mean of three copies, and the black line is a linear fit whose slope gives $L_k^\square$. (c) Same as (a) for series-pair capacitors of five plate areas $A$. Black lines are fits to a capacitance $C$ in series with a parasitic series inductance $L_s$, $\mathrm{Im}(Z)=\omega L_s-1/(\omega C)$. (d) Capacitance $C$ against plate area $A$. Each symbol is the mean of five copies, and the black line is a fit to $C=\varepsilon_0\varepsilon_r A/(2d) + C_0$, whose slope gives $\varepsilon_r$. Colors and symbols mark the structure dimensions given in the legends of (b) and (d).}
 \label{fig2:onchip}
\end{figure}


To characterize the material properties of the NbTiN film and the SiN$_x$ dielectric, we use a cryogenic probe station equipped with two ground-signal-ground probes allowing for on-chip one- or two-port measurements at 4~K (see Appendix~\ref{app:probestation}). Using a calibration substrate with through-reflect-match structures, the scattering parameters are calibrated to the probe reference planes~\cite{cherednichenko_low_2021}. We determine the kinetic inductance per square of the NbTiN film from one-port measurements of shunt inductors. We measure three nominally identical inductors at each of three lengths, with a linewidth of $w = 1~\mu$m. We convert the measured reflection coefficient $S_{11}$ to the input impedance according to
\begin{equation}
Z = Z_0 \frac{1+S_{11}}{1-S_{11}},
\end{equation}
with $Z_0 = 50~\Omega$. We extract the inductance from the imaginary part of the impedance [Fig.~\ref{fig2:onchip}(a)]. We fit an equivalent circuit model comprising an inductance $L$ shunted by the parasitic capacitance of the structure $C_p$ to the measured response from 0.1 to 16~GHz according to
\begin{equation}
\mathrm{Im}(Z) = \frac{\omega L}{1-\omega^2 L C_p}.
\end{equation}

The fitted inductance $L$ contains a geometric contribution $L_\mathrm{geo} \approx (1.33~\mathrm{pH}/\mu\mathrm{m})\,l + 36$~pH, which we obtain by fitting the same model to EM simulations of the structures with the sheet inductance set to zero. The remaining kinetic inductance scales with the number of squares $l/w$,
\begin{equation}
L - L_\mathrm{geo} = L_k^\square \frac{l}{w} + L_0,
\end{equation}
where $L_k^\square$ is the kinetic inductance per square and $L_0 = 30 \pm 21$~pH is a length-independent offset attributed to other parasitic effects not captured by the simulations or the equivalent circuit model. A linear fit [Fig.~\ref{fig2:onchip}(b)] gives $L_k^\square = 9.5 \pm 0.2$~pH per square. As discussed in Appendix~\ref{app:materials}, $L_k^\square$ remains approximately constant down to millikelvin temperatures.


In a similar manner, we determine the relative permittivity of the SiN$_x$ dielectric from one-port measurements of parallel-plate capacitors. Each structure consists of two parallel-plate capacitors connected in series through a shared bottom plate. We measure five nominally identical structures for each square top-plate width, ranging from 20 to 100~$\mu$m. We fit a model accounting for the parasitic series inductance $L_s$ to the imaginary part of the measured impedance [Fig.~\ref{fig2:onchip}(c)] according to
\begin{equation}
\mathrm{Im}(Z) = \omega L_s - \frac{1}{\omega C}.
\end{equation}
The extracted capacitance scales linearly with the plate area $A$,
\begin{equation}
C = \frac{\varepsilon_0 \varepsilon_r A}{2d} + C_0,
\end{equation}
where the factor 2 accounts for the two capacitors in series, $d$ is the dielectric thickness, and $C_0$ is an area-independent offset attributed to the probe contact pads. From the linear fit [Fig.~\ref{fig2:onchip}(d)], we obtain a capacitance per unit area $\varepsilon_0\varepsilon_r/d = 0.455 \pm 0.003$~fF/$\mu$m$^2$ and an offset $C_0 = 25.4 \pm 0.3$~fF. For a dielectric thickness of $d = 120$~nm, this gives $\varepsilon_r = 6.2 \pm 0.3$, at the low end of the values from 6.3 to 7.2 reported for plasma-enhanced chemical vapor deposited (PECVD) SiN$_x$, which decrease with increasing nitrogen content~\cite{almoussi_structural_2025, paik_reducing_2010}.

\subsection{Filters and dc block} 
\label{sec:passives}

\begin{figure}[tp]
   \centering
   \includegraphics[width=\columnwidth]{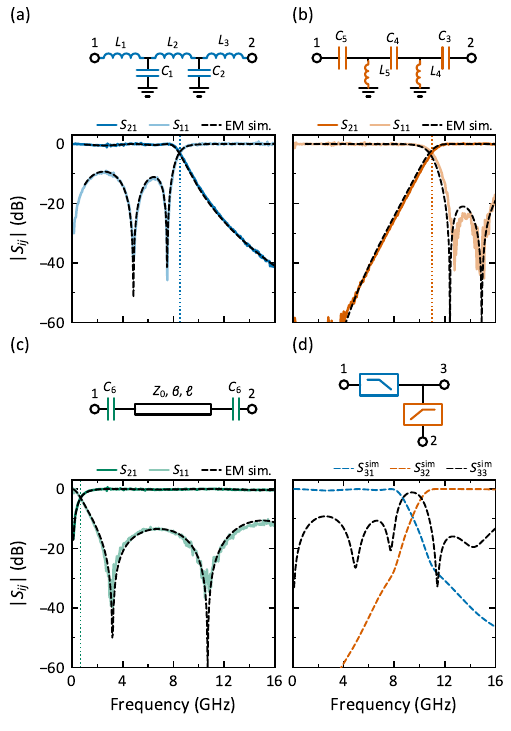}
   \caption{\textbf{Integrated passive components characterized in isolation at 4~K.} (a)--(c) Transmission $|S_{21}|$ (dark) and reflection $|S_{11}|$ (light) of the test structures of (a) the low-pass filter, (b) the high-pass filter, and (c) the dc block. Black dashed lines are EM simulations of the same geometries. Dotted vertical lines mark the measured $-3$~dB cutoff. (d) EM simulation of the diplexer as implemented on the TWPA chip, with port 1 at the signal input, port 2 at the pump input, and port 3 toward the ATL: transmission through the low-pass branch ($S_{31}^\mathrm{sim}$) and the high-pass branch ($S_{32}^\mathrm{sim}$), and reflection at the common port ($S_{33}^\mathrm{sim}$). For each panel, the equivalent circuit models of the corresponding components are shown above it.   }
   \label{fig3:passives}
\end{figure}

We measure the low-pass, high-pass, and dc-block test structures individually as two-port devices at 4~K using the cryogenic probe station and calibration described in Sec.~\ref{sec:materials}. We compare the measured filter responses with EM simulations using $\varepsilon_r$ and $L_k^\square$ extracted in Sec.~\ref{sec:materials}, and the low-power dielectric loss tangent of $10^{-3}$ from Appendix~\ref{app:dielectric_loss} [Fig.~\ref{fig3:passives}(a,b)]. The low-pass and high-pass filters have $-3$~dB cutoff frequencies of 8.51 and 10.98~GHz, respectively, both within 2\,\% of the simulated values. The filters exhibit maximum insertion losses of 0.6~dB from 4 to 8~GHz for the low-pass filter and 0.2~dB from 12 to 16~GHz for the high-pass filter. In both structures, the measured insertion loss agrees on average with the mismatch loss $-10\log_{10}(1-|S_{11}|^2)$ to within 0.02~dB, indicating that impedance mismatch, rather than dissipation, accounts for the loss. The dc block [Fig.~\ref{fig3:passives}(c)] has a low-frequency cutoff of 0.68~GHz and a maximum insertion loss of 0.6~dB from 4 to 16~GHz.

The diplexer integrated into the TWPA employs a design similar to that of the individual filter test structures. Since the cryogenic probe station is limited to two-port measurements, we characterize the three-port diplexer with EM simulations of its full layout, including the junction of the two branches and its parasitics. The simulated response [Fig.~\ref{fig3:passives}(d)] yields cutoff frequencies of 8.67 and 10.16~GHz for the low-pass and high-pass branches, respectively. The insertion loss remains below 0.39~dB from 4 to 8~GHz through the low-pass branch, which carries the signal, and below 0.21~dB from 11 to 16~GHz through the high-pass branch, which carries the pump tone, with more than 26~dB isolation between the two bands. The return loss at the common port exceeds 10.7~dB in both bands, corresponding to a maximum mismatch loss of 0.39~dB. As with the individual filters, the close agreement between mismatch and insertion losses indicates that impedance mismatch, rather than dissipation, dominates the diplexer insertion loss.

\subsection{Artificial transmission line} 
\label{sec:atl}

\begin{figure*}[t]
    \centering
    \includegraphics[width=\textwidth]{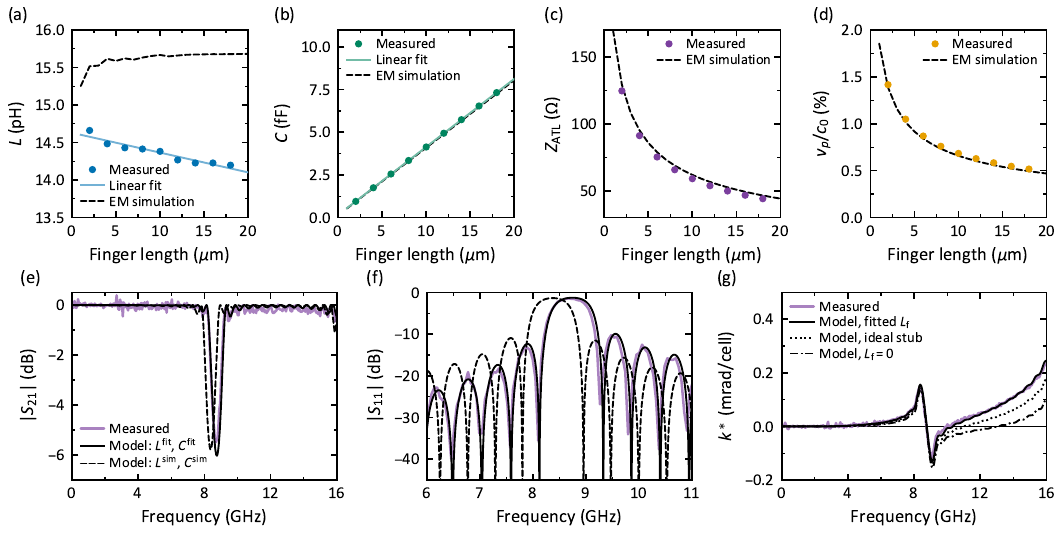}
    
    \caption{\textbf{Characterization of the artificial transmission line at 4~K.} (a)--(d) Unit-cell inductance $L$, capacitance $C$, characteristic impedance $Z_\mathrm{ATL}$, and normalized phase velocity $v_p/c_0$ as functions of capacitor finger length for uniform 630-cell transmission lines. Filled circles are extracted from measured S-parameters, dashed lines connect EM simulations at finger lengths from 1 to 20~$\mu$m in 1~$\mu$m steps, using the material parameters of Sec.~\ref{sec:materials}, and solid lines are linear fits to (a) and (b). (e),(f) Measured transmission $|S_{21}|$ and reflection $|S_{11}|$ of a short test TWPA (light lines), compared with unit-cell model predictions based on parameters extracted from the uniform lines (solid) and EM simulations (dashed). Panel (f) shows the stopband region. (g) Dispersive wavenumber per cell $k^\ast$: measurement (light line) and unit-cell models with fitted finger inductance (solid), ideal-stub inductance from Eq.~\eqref{eq:finger_circuit_model} (dotted), and zero finger inductance (dash-dotted).}
        \label{fig4:atl}
\end{figure*}

To characterize how $L$ and $C$ depend on the finger length $\ell$, we measure uniform lines of $N = 630$ cells with finger lengths from 2 to 18~$\mu$m. These lines are fabricated on the same chip as the test structures of Sec.~\ref{sec:materials}. We measure the lines as two-port devices at 4~K using the same probe station (see Appendix~\ref{app:probestation}), cooldown, and calibration, and record their full scattering matrices from 0.1 to 16~GHz. Representative measured scattering parameters for these lines are shown in Appendix~\ref{app:atl_fit}. 

We model each line as a cascade of identical unit cells~\cite{malnou_three-wave_2021}, each with the transmission (\textit{ABCD}) matrix
\begin{equation}
    T_\mathrm{cell} =
    \begin{bmatrix} 1 & i\omega L \\ 0 & 1 \end{bmatrix}
    \begin{bmatrix} 1 & 0 \\ Y & 1 \end{bmatrix},
    \label{eq:Tcell}
\end{equation}
where $Y$ is the admittance of the two fingers to ground,
\begin{equation}
    Y = \frac{2 i\omega C}{2 - \omega^2 L_\mathrm{f} C}.
    \label{eq:Yfinger}
\end{equation}
The \textit{ABCD} matrix of a uniform line of $N$ cells is then $T_\mathrm{cell}^N$. Each finger behaves as an open-circuit stub, with input impedance
\begin{equation}
    Z_\mathrm{stub} = -iZ_\mathrm{s}\cot(\beta \ell),
\end{equation}
with the phase constant $\beta = \omega\sqrt{L'C'}$ and characteristic impedance $Z_\mathrm{s} = \sqrt{L'/C'}$, where $L' = L_k^\square/w$ and $C' = C/(2\ell)$ are the inductance and capacitance per unit length of the finger. In the long-wavelength limit, $\beta\ell \ll 1$, the input impedance of the finger can be approximated by a series combination of a finger inductance $L_\mathrm{f}$ and a finger capacitance $C/2$ to ground, by keeping the first two terms in $\cot x \simeq 1/x - x/3$, giving
\begin{equation}
    \label{eq:finger_circuit_model}
    Z_\mathrm{stub} \simeq \frac{1}{i\omega C/2} + i\omega \frac{1}{3}L_k^\square\frac{\ell}{w},
\end{equation}
where $L_\mathrm{f} = L_k^\square \ell/(3w)$ is the finger inductance of an ideal stub.

By fitting the unit-cell model with $N=630$ and $L_\mathrm{f}$ estimated from Eq.~\eqref{eq:finger_circuit_model} to the measured S-parameters of each line, we extract the inductance and capacitance per unit cell of each line [Fig.~\ref{fig4:atl}(a,b)]. From these values, we compute the characteristic impedance and phase velocity, and compare them with EM simulations using the material parameters extracted in Sec.~\ref{sec:materials} [Fig.~\ref{fig4:atl}(c,d)]. In the EM simulations, we obtain $L$ and $C$ of a cell from the odd- and even-mode input impedances of a section of identical cells, whose symmetry plane acts as a short and an open, respectively~\cite{eberspacher_dispersion_2013}. The cell inductance decreases by 3\,\% from 2 to 18~$\mu$m and lies on average 8\,\% below the simulation. The capacitance increases linearly with $\ell$ and lies on average 1\,\% above the simulation. The impedance is therefore 5\,\% lower and the phase velocity 4\,\% higher than simulated. 

On the same chip, we also measure a short version of the TWPA line, comprising $N_\mathrm{sc} = 16$ supercells, each containing $N_\mathrm{u} = 188$ unloaded cells with $\ell_\mathrm{u} = 14.2~\mu\mathrm{m}$ and $N_\mathrm{l} = 16$ loaded cells with $\ell_\mathrm{l} = 4.7~\mu\mathrm{m}$. From the linear fits of $L$ and $C$ [Fig.~\ref{fig4:atl}(a,b)], the corresponding impedances of the unloaded and loaded cells are $Z_\mathrm{u} = 49.5~\Omega$ and $Z_\mathrm{l} = 84.5~\Omega$, respectively. We predict the scattering parameters of the short TWPA by cascading the unloaded and loaded cell matrices, again using $L$ and $C$ from the linear fits [Fig.~\ref{fig4:atl}(a,b)] and $L_\mathrm{f}$ from Eq.~\eqref{eq:finger_circuit_model}. In the transmission and reflection [Fig.~\ref{fig4:atl}(e,f)], the measured stopband largely overlaps with that of the circuit model. The measured and modeled stopbands are centered at 8.71 and 8.74~GHz, respectively. The deviation of the model with EM-derived parameters is attributed to an overestimation of the cell inductance, likely because the model does not fully capture the actual geometry of the patterned trace near the center of the unit cell. Small geometric differences in this region could substantially affect the area for which the current is distributed.

We also examine the transmission phase of the same short TWPA. From its unwrapped phase, we obtain the wavenumber per cell, $k = -\arg(S_{21})/N$, with $N = N_\mathrm{sc}(N_\mathrm{u}+N_\mathrm{l})$, and its dispersive part $k^\ast = k-k_0$, where $k_0$ is a linear fit of $k$ below 3~GHz~\cite{malnou_three-wave_2021}. Above the stopband, the ideal-stub finger inductance of Eq.~\eqref{eq:finger_circuit_model} underestimates the measured dispersion, while neglecting finger inductance gives $k^\ast$ close to zero up to 13~GHz [Fig.~\ref{fig4:atl}(g)]. We therefore write the finger inductance as $L_\mathrm{f} = \chi_\mathrm{f} L_k^\square \ell/w$, where $\chi_\mathrm{f} = 1/3$ for the ideal stub of Eq.~\eqref{eq:finger_circuit_model}, and fit $\chi_\mathrm{f}$ to $k^\ast$ over the full measurement range, with $L$ and $C$ fixed from the linear fits [Fig.~\ref{fig4:atl}(a,b)]. The fit gives $\chi_\mathrm{f} = 0.66$, larger than the ideal-stub value of 1/3, which corresponds to $L_\mathrm{f} = 354$ and 117~pH for the unloaded and loaded cells, respectively.

With the corrected finger inductance, the model predicts the linear degenerate phase-matching condition, $k(\omega_\mathrm{p}) = 2k(\omega_\mathrm{p}/2)$, at $\omega_\mathrm{p}/2\pi = 10.96$~GHz, compared with 12.48~GHz for the ideal-stub finger inductance. The Bloch dispersion and its dependence on finger inductance are derived in Appendix~\ref{app:bloch_dispersion}. These predictions exclude phase shifts induced by the pump and dc current~\cite{malnou_three-wave_2021}. From the dc-induced phase shift of the short TWPA at 4~K, we obtain scaling currents of $I_2^\ast = 1.51$~mA and $I_4^\ast = 1.12$~mA for the quadratic and quartic terms of the kinetic inductance, respectively (Appendix~\ref{app:nonlinearity}). Appendix~\ref{app:parameters} summarizes all material and ATL parameters.

\begin{figure*}[t]
    \centering
    \includegraphics[width=\textwidth]{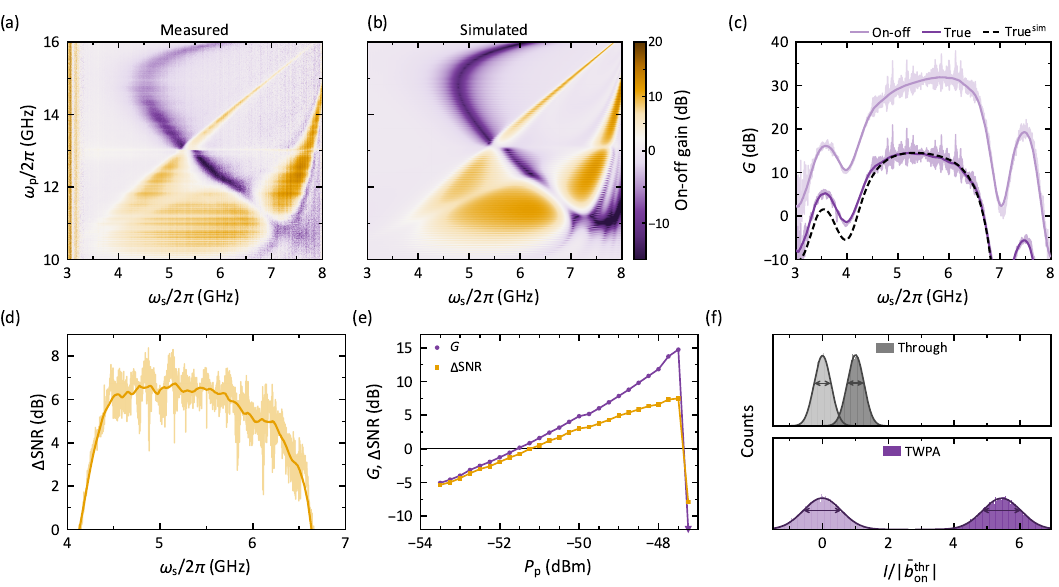}
    \caption{\textbf{Gain and noise performance of the TWPA at millikelvin temperature.} (a) Measured and (b) simulated on-off gain against signal frequency $\omega_\mathrm{s}$ and pump frequency $\omega_\mathrm{p}$, at a bias current of 220~$\mu$A and $P_\mathrm{p}$ of $-52$~dBm at the TWPA input. (c) On-off and true gain against $\omega_\mathrm{s}$ at $\omega_\mathrm{p}/2\pi = 11$~GHz and the optimal $P_\mathrm{p}$ of $-47.5$~dBm. Light traces are raw data, dark traces are smoothed over 200~MHz, and the black dashed line is the simulated true gain, smoothed in the same way. (d) Signal-to-noise ratio (SNR) improvement $\Delta\mathrm{SNR}$ of the TWPA branch over the through line at the optimal pump power, raw (light) and smoothed (dark). (e) True gain $G$ (circles) and $\Delta\mathrm{SNR}$ (squares) at $\omega_\mathrm{s} = \omega_\mathrm{q}$ ($\omega_\mathrm{q}/2\pi = 5.489$~GHz) against $P_\mathrm{p}$. (f) Histograms of the in-phase component $I$ of the samples with the tone off (light) and on (dark), for the through line (top) and the TWPA (bottom), in units of the through-line tone amplitude. Lines are Gaussian fits to the data; arrows mark $\pm 1$ standard deviation.}
    \label{fig5:gain}
\end{figure*}

\section{Amplifier performance at 10~mK}
\label{sec:performance}

Having characterized the material properties and constituent circuits at 4~K, we evaluate the gain, added noise, and power handling of the full amplifier at the 10~mK stage of a dilution refrigerator. The amplifier consists of a 7~mm $\times$ 7~mm chip mounted in a sample holder, with a 145-mm-long ATL of $N_\mathrm{sc} = 1420$ supercells placed between two on-chip biasing networks, each consisting of a signal/pump diplexer and a bias tee to enable 3WM, as characterized in Secs.~\ref{sec:passives} and \ref{sec:atl}. 

\subsection{Gain} 
\label{sec:gain}

We connect the TWPA [Fig.~\ref{fig1:device}(f)] between two cryogenic mechanical switches, which route the signal to either the TWPA or a through line (see Appendix~\ref{app:wiring}), and measure the transmission $S_{21}$ of each branch with a vector network analyzer (VNA). The cables in the two branches are of the same type and matched in length, so the through line serves as a reference for the true gain and SNR improvement of the device. We define the true gain as the TWPA transmission relative to the through line, and the on-off gain as the ratio of the pumped to the unpumped TWPA transmission. 

To map the phase-matched gain region~\cite{malnou_three-wave_2021, howeKineticInductanceTraveling2025}, we apply a dc bias current of 220~$\mu$A and sweep the pump frequency from 10 to 16~GHz at low pump power, revealing the amplification region [Fig.~\ref{fig5:gain}(a)]. We compare the measured gain with a coupled-mode simulation of the device~\cite{twpasolver} [Fig.~\ref{fig5:gain}(b)], based on the circuit model of Sec.~\ref{sec:atl}. The simulation includes reflections at both ends of the line, which we terminate with the on-chip diplexers from their EM simulation [Fig.~\ref{fig3:passives}(d)] and, in the pump branch, with an empirical lumped network (Table~\ref{tab:atl}) that reproduces the measured amplitude of the gain ripple against pump frequency. In this model, the kinetic inductance is scaled by 1.055 to reproduce the lower stopband edge of the amplifier at 8.17~GHz, and $\chi_\mathrm{f}$ is set to 0.5 to reproduce the gain profile. We attribute both adjustments to device-to-device variation between the short test line and the amplifier chip. Besides the pump, signal, and idler at $\omega_\mathrm{i} = \omega_\mathrm{p} - \omega_\mathrm{s}$, the simulation includes the second pump harmonic at $2\omega_\mathrm{p}$ and the up-converted tones at $\omega_\mathrm{p}+\omega_\mathrm{s}$ and $\omega_\mathrm{p}+\omega_\mathrm{i}$. The signal, idler, and up-converted tones experience the effective loss tangent of the unpumped TWPA. For the pump, we use the saturated loss tangent $\tan\delta_\mathrm{p}=1/Q_\mathrm{i}=10^{-5}$ extracted from the high-power response of lumped-element resonators (Appendix~\ref{app:dielectric_loss}). With these adjustments, the simulated map reproduces the measured one, including the position and extent of the gain region and the regions of negative on-off gain around it [Fig.~\ref{fig5:gain}(a,b)].

At the same dc bias, we pump the TWPA at 11.0~GHz, inside the gain region [Fig.~\ref{fig5:gain}(a)], near the linear degenerate phase-matching point predicted in Sec.~\ref{sec:atl}. We estimate the pump-line attenuation by adjusting the pump power in the simulation to reproduce the measured gain profile at this pump frequency, which gives $A_\mathrm{p} = 51 \pm 2$~dB. We use this attenuation to refer the quoted pump power, $P_\mathrm{p}$, to the TWPA input. We operate the TWPA at the optimal pump power $P_\mathrm{p} \approx -47.5$~dBm, which maximizes the gain at $\omega_\mathrm{q}$ (see Sec.~\ref{sec:snr_improvement} below).

At the optimal pump power, we compare the on-off and true gain with the simulated true gain [Fig.~\ref{fig5:gain}(c)]. Within the 3~dB bandwidth of the true gain, $B_\mathrm{3dB} = 1.63$~GHz (4.56--6.18~GHz), the smoothed traces (200~MHz moving average) reach a mean amplification of 30.1~dB for the on-off gain and $G_\mathrm{3dB} = 13.4$~dB for the true gain. In this band, the simulated true gain agrees with the measured one within 0.4~dB rms. The on-off gain exceeds the true gain by 16.81~dB, consistent with the insertion loss of the unpumped TWPA relative to the through line, which we attribute to dielectric loss in the SiN$_x$ and study in more detail in Sec.~\ref{sec:loss}.

\subsection{Signal-to-noise ratio improvement} 
\label{sec:snr_improvement}

At the optimal pump power, we compare the TWPA with the through line using $K$ repeated measurements $S_{21}^{(j)}$ of the complex transmission coefficient of each branch. At each frequency, we compute the mean transmission
\begin{equation}
    \mu = \frac{1}{K}\sum_{j=1}^{K} S_{21}^{(j)}
    \label{eq:snr_mean}
\end{equation}
and its variance
\begin{equation}
    \sigma_S^2 = \frac{1}{K-1}\sum_{j=1}^{K}\left|S_{21}^{(j)} - \mu\right|^2 ,
    \label{eq:snr_var}
\end{equation}
and take the ratio of the squared magnitude of the mean, $|\mu|^2$, to the variance as the SNR of the branch,
\begin{equation}
    \mathrm{SNR} = \frac{|\mu|^2}{\sigma_S^2} .
    \label{eq:snr}
\end{equation}
The true gain of the TWPA is then $G = |\mu^\mathrm{TWPA}|^2/|\mu^\mathrm{thr}|^2$, and the SNR improvement is $\Delta\mathrm{SNR} = \mathrm{SNR}^\mathrm{TWPA}/\mathrm{SNR}^\mathrm{thr}$. The SNR improvement at the optimal pump power extends over the full gain band [Fig.~\ref{fig5:gain}(d)]. Within the amplifier bandwidth $B_\mathrm{3dB}$, the $\Delta\mathrm{SNR}$ trace smoothed over 200~MHz has a mean of 6.1~dB. We measure the true gain and $\Delta\mathrm{SNR}$ at a single frequency (see also Sec.~\ref{sec:noise} below), while sweeping the pump power [Fig.~\ref{fig5:gain}(e)]. Both increase with $P_\mathrm{p}$ up to maxima of 14.8 and 7.5~dB at $-47.5$~dBm.

\subsection{Added noise} 
\label{sec:noise}

To provide an absolute measurement of the noise added by the TWPA, we take advantage of a fixed-frequency transmon qubit coupled to a waveguide~\cite{scigliuzzo_primary_2020}, measured in reflection through a circulator on a third branch of the switch (see Appendix~\ref{app:wiring}). From the reflection of the qubit as a function of the VNA source power, we extract the input-line attenuation $A$ and the thermal occupation of the incident microwave mode, $n_\mathrm{th} = 0.003$ (Appendix~\ref{app:power_calibration}). We de-embed $A$ to the TWPA input, giving $A' = 101.1 \pm 0.2$~dB, which sets the reference plane for the input-referred added noise of the TWPA, $N_\mathrm{add}$, expressed in photons at the qubit frequency $\omega_\mathrm{q}/2\pi \approx 5.5$~GHz.

We perform the noise measurement on both the through and the TWPA branches~\cite{wangHighEfficiencyLowLossFloquetmode2025, chang_josephson_2025}, at the same input power and receiver settings, and obtain $N_\mathrm{sys}^\mathrm{thr} = 13.0 \pm 0.7$ photons and $N_\mathrm{sys}^\mathrm{TWPA} = 2.2 \pm 0.1$ photons (see Appendix~\ref{app:added_noise_measurement}). To compare the two branches on a common scale, we rotate the samples of each branch so that its mean tone lies along the positive $I$ axis, and divide both by the tone amplitude of the through line, $|\bar b^\mathrm{thr}_\mathrm{on}|$. The tone then sits at $I = 1$ for the through line and at $I = \sqrt{G}$ for the TWPA [Fig.~\ref{fig5:gain}(f)]. The TWPA broadens the noise distribution but moves the tone farther from the origin, which increases the separation of the tone from the noise.

To obtain the added noise of the TWPA, we subtract two contributions from the measured system noise. The first is the input noise $N_\mathrm{in}=1/2+n_\mathrm{th}\approx0.50$ photons, including vacuum and thermal fluctuations. The second is the noise added by the downstream chain, which we determine from the through measurement and refer to the TWPA input by dividing by the gain $G$. We thus obtain
\begin{equation}
    N_\mathrm{add}
    = N_\mathrm{sys}^\mathrm{TWPA} - N_\mathrm{in}
    - \frac{N_\mathrm{sys}^\mathrm{thr} - N_\mathrm{in}}{G},
    \label{eq:nadd}
\end{equation}
and obtain $N_\mathrm{add} = 1.3 \pm 0.1$ photons.

\subsection{Insertion loss}
\label{sec:loss}

\begin{figure}[tbp]
    \centering
    \includegraphics[width=\columnwidth]{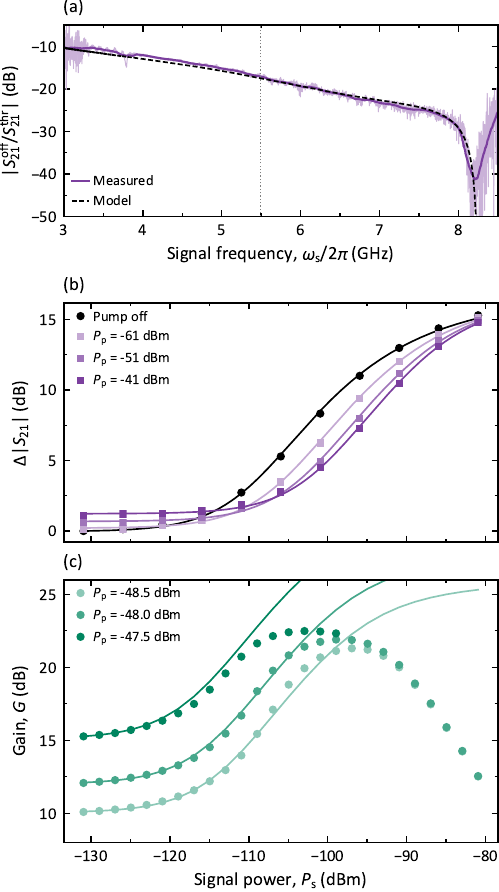}
    \caption{\textbf{Insertion loss and power handling of the TWPA.} (a) Transmission of the unpumped TWPA relative to the through line, $|S_{21}^\mathrm{off}/S_{21}^\mathrm{thr}|$, versus signal frequency $\omega_\mathrm{s}$. Light and dark traces show the raw data and the data smoothed over 200~MHz, respectively. The dashed line shows the transmission predicted by the circuit model with effective loss tangent $\tan\delta_\mathrm{eff}$. The dotted line marks $\omega_\mathrm{q}$. (b) Change in transmission $\Delta|S_{21}|$ in dB at $\omega_\mathrm{q}/2\pi=5.489$~GHz relative to the pump-off small-signal value, versus input signal power $P_\mathrm{s}$ at zero dc bias. Circles mark the mean of six pump-off sweeps, and error bars indicate one sample standard deviation. Squares mark measurements with an 11~GHz pump at $P_\mathrm{p}=-61$, $-51$, and $-41$~dBm. Lines are fits of Eqs.~(\ref{eq:tls_sat}) and~(\ref{eq:tls_pump}) to the pump-off and pump-on data, respectively. (c) True gain $G$ at $\omega_\mathrm{q}$ versus $P_\mathrm{s}$ at a dc bias of 220~$\mu$A and pump powers $P_\mathrm{p}=-48.5$, $-48.0$, and $-47.5$~dBm. Circles mark the measured gain. Lines show the gain $G_\mathrm{TLS}$ predicted from saturation of the two-level-system (TLS) loss alone [Eq.~(\ref{eq:g_tls})]. The trace at $-47.5$~dBm ends at the last point before switching.}
    \label{fig6:power}
\end{figure}

We measure an insertion loss of 16.8~dB at $\omega_\mathrm{q}/2\pi\approx5.5$~GHz for the unpumped TWPA [Fig.~\ref{fig6:power}(a)]. In the circuit model, we represent the loss by a conductance $\omega_\mathrm{s}C\tan\delta_\mathrm{eff}$ in parallel with the ATL unit-cell capacitance, $C$. Fitting the model to the transmission from 4 to 8~GHz gives $\tan\delta_\mathrm{eff}=1.38\times10^{-3}$. For comparison, we measure low-power loss tangents from $1.08\times10^{-3}$ to $1.16\times10^{-3}$ in lumped-element resonators with parallel-plate capacitors made from the same SiN$_x$ dielectric (Appendix~\ref{app:dielectric_loss}). The resonator loss decreases with increasing drive power, consistent with saturation of two-level systems (TLSs)~\cite{phillips_two-level_1987,mcrae_materials_2020}.

To characterize the power dependence of the TWPA insertion loss, we sweep the input signal power $P_\mathrm{s}$ at zero dc bias, for which 3WM is absent. To reach higher signal powers, we remove a 20-dB room-temperature attenuator from the input line (Appendix~\ref{app:wiring}). With the pump off, the transmission at $\omega_\mathrm{q}$ rises by 15.3~dB as $P_\mathrm{s}$ increases from $-131$ to $-81$~dBm and continues to rise at the highest applied power [Fig.~\ref{fig6:power}(b)]. We describe the increase in transmission from its low-power limit, in dB, by the TLS saturation law
\begin{equation}
    \Delta|S_{21}| = A_0\left[1-\left(1+\frac{P_\mathrm{s}}{P_\mathrm{c}}\right)^{-\beta/2}\right],
    \label{eq:tls_sat}
\end{equation}
where $A_0$ is the saturable loss in dB and $P_\mathrm{c}$ is the critical signal power for TLS saturation referred to the TWPA input. We fix $A_0$ to the measured low-power insertion loss of 16.81~dB and obtain $P_\mathrm{c}=(-109.0\pm0.4)$~dBm and $\beta=0.71\pm0.03$. The fitted exponent gives more gradual saturation than the $\beta=1$ dependence of the standard tunneling model~\cite{phillips_two-level_1987}, as observed in planar resonators~\cite{wang_improving_2009,macha_losses_2010,khalil_loss_2011}. The insertion loss is still decreasing at the highest available input power. 

With the dc bias still at zero, we observe three effects of the pump at $\omega_\mathrm{p}/2\pi=11.0$~GHz [Fig.~\ref{fig6:power}(b)]. First, the pump increases the small-signal transmission by up to 1.1~dB. Second, saturation shifts to higher signal powers as the pump power increases. Third, this shift diminishes at high $P_\mathrm{s}$, where the transmission curves for different pump powers approach one another. Measured from the same pump-off reference, the increase in transmission becomes
\begin{equation}
    \Delta|S_{21}| = A_0\left[1-(1-\epsilon)\left(1+\frac{P_\mathrm{s}}{P_\mathrm{c}^\mathrm{on}(P_\mathrm{s})}\right)^{-\beta/2}\right],
    \label{eq:tls_pump}
\end{equation}
where $(1-\epsilon)A_0$ is the small-signal loss with the pump on and $\epsilon$ is the fraction of the small-signal loss removed by the pump. We describe the shift in critical power by
\begin{equation}
    P_\mathrm{c}^\mathrm{on}(P) = P_\mathrm{c}\left(1+\frac{\eta}{1+P/P_x}\right),
    \label{eq:pc_eff}
\end{equation}
where $\eta$ is the fractional shift at low signal power and $P_x$ is the signal power at which the shift falls by half. We retain the pump-off values of $A_0$, $P_\mathrm{c}$, and $\beta$ and fit $\epsilon$ and $\eta$ at each pump power with a common $P_x=(-87.3\pm0.3)$~dBm. As $P_\mathrm{p}$ increases from $-61$ to $-41$~dBm, $\epsilon$ rises from 0.014 to 0.075 and $\eta$ from 1.4 to 6.1. The reduced loss and the increased critical power are both consistent with a pump-induced rise of the TLS temperature $T$, which lowers the resonant absorption through the factor $\tanh(\hbar\omega_\mathrm{q}/2k_\mathrm{B}T)$ and increases the critical power~\cite{phillips_two-level_1987}. A rise of the chip temperature under a pump tone has been observed in a kinetic-inductance TWPA~\cite{wheeler_sub-kelvin_2020}. We have not measured the temperature dependence of the loss, which would be needed to confirm this mechanism.

\subsection{Power handling}
\label{sec:power}

At a dc bias of 220~$\mu$A, the gain rises by 7 to 11~dB above its small-signal value before decreasing [Fig.~\ref{fig6:power}(c)]. At all three pump powers, the gain first exceeds its small-signal value by 1~dB near $P_\mathrm{s}=-120$~dBm. At $P_\mathrm{p}=-48.5$ and $-48.0$~dBm, the gain subsequently falls 1~dB below its peak near $P_\mathrm{s}=-92$~dBm. At $P_\mathrm{p}=-47.5$~dBm, it drops abruptly near $P_\mathrm{s}=-98$~dBm, indicating that the device is operating near its stable limit at this bias point. For comparison, the lossless pump-depletion model predicts 1~dB of compression relative to the small-signal gain at $P_\mathrm{1dB}\approx P_\mathrm{p}/(4G_0)$~\cite{gaydamachenko_rf-squid-based_2025}, about 26 to 29~dB above the input powers at which we observe the gain decrease or the gain drop abruptly.

We model the initial rise in gain as the result of TLS saturation alone, with the parametric amplification fixed at its small-signal value, so that only the TLS loss depends on $P_\mathrm{s}$. The amplified field is expected to saturate TLSs more strongly toward the output of a TWPA~\cite{qiu_broadband_2023}. We account for the increase in signal power along the line by evaluating the zero-bias saturation law at $\bar{G}P_\mathrm{s}$, where $\bar{G}$ is the ratio of the line-averaged signal powers with and without amplification at the same input power. Including saturation by the signal alone and neglecting the contribution of the idler at $(\omega_\mathrm{p}-\omega_\mathrm{s})/2\pi=5.51$~GHz, we write the gain in dB as
\begin{equation}
    G_\mathrm{TLS}(P_\mathrm{s}) = G_\mathrm{ss} + (1-\epsilon)A_0\left[1-\left(1+\frac{\bar{G}P_\mathrm{s}}{P_\mathrm{c}^\mathrm{on}(\bar{G}P_\mathrm{s})}\right)^{-\beta/2}\right],
    \label{eq:g_tls}
\end{equation}
where $G_\mathrm{ss}$ is the small-signal gain in dB. We take $\epsilon$ and $\eta$ from the zero-bias sweeps at the same pump powers. Assuming phase matching and equal signal and idler loss, we obtain
\begin{equation}
    \bar{G} = \frac{\int_0^L e^{-2\alpha z}\cosh^2(gz)\,\mathrm{d}z}{\int_0^L e^{-2\alpha z}\,\mathrm{d}z},
    \label{eq:line_averaged_gain}
\end{equation}
where $L$ is the line length and $\alpha$ is the amplitude attenuation coefficient. We determine $\alpha$ from the small-signal loss, $2\alpha L=(1-\epsilon)A_0\ln(10)/10$, and $g$ from the measured small-signal power gain in linear units, $G_\mathrm{ss}^\mathrm{lin}=e^{-2\alpha L}\cosh^2(gL)$. 

We take $G_\mathrm{ss}$ as the gain in the limit $P_\mathrm{s}\to0$, obtained from the mean measured gain for $P_\mathrm{s}<-125$~dBm by subtracting the rise that Eq.~(\ref{eq:g_tls}) predicts at these powers, 0.12 to 0.27~dB. With all TLS parameters taken from the zero-bias sweeps and $G_\mathrm{ss}$ from the low-power gain, $G_\mathrm{TLS}$ reproduces the measured gain for $P_\mathrm{s}\leq-110$~dBm with root-mean-square deviations of 0.11, 0.15, and 0.39~dB at $P_\mathrm{p}=-48.5$, $-48.0$, and $-47.5$~dBm, respectively [Fig.~\ref{fig6:power}(c)]. The model describes only the gain expansion and does not capture the subsequent compression, whose mechanism we do not study here. At $\omega_\mathrm{q}$, gain expansion consistent with TLS saturation sets the upper limit of the 1-dB linear operating range near $P_\mathrm{s}=-120$~dBm.

\section{Conclusion}

We demonstrate a NbTiN kinetic-inductance TWPA with on-chip diplexers and bias tees, integrating the nonlinear transmission line and its pump and dc biasing circuitry on a 7~mm $\times$ 7~mm chip. At 10~mK, we obtain a mean true gain of 13.4~dB over a 1.63~GHz bandwidth and a mean SNR improvement of 6.1~dB at an estimated input pump power of $-47.5$~dBm. We attribute the low pump power to the 250-nm linewidth of the ATL, which yields a scaling current of $I_2^\ast = 1.51$~mA despite the modest sheet kinetic inductance compared with previously demonstrated KI-TWPAs~\cite{giachero_kinetic_2024,howeKineticInductanceTraveling2025}.

Calibrated on-chip measurements at 4~K provide a systematic method for determining the material parameters, passive-component responses, and ATL properties. In particular, resolving the contribution of the capacitor-finger inductance allows the circuit model to reproduce the measured dispersion and predict the phase-matching region. Using the component measurements to constrain the model, together with device-specific adjustments to the kinetic and finger inductances and estimates of loss and pump power, the amplifier simulations agree well with the measured gain response. This connection between component characterization and amplifier performance provides a practical basis for designing and evaluating integrated TWPAs.

Dielectric loss in the SiN$_x$ film is the principal limitation of the present device. Despite the unpumped insertion loss of 16.8~dB at $\omega_\mathrm{q}$, we measure an added noise of $1.3\pm0.1$ photons. Replacing the SiN$_x$ film with a lower-loss dielectric offers a direct route to improving performance while retaining the integrated architecture. Amorphous silicon is a promising candidate, with low-power loss tangents approaching $10^{-5}$~\cite{hahnle_superconducting_2021, defrance_characterization_2024}. A higher sheet kinetic inductance would allow wider ATL features for the same target gain, potentially improving fabrication yield. The methods presented here provide a systematic basis for evaluating alternative material stacks and characterizing individual circuit components prior to full amplifier fabrication, supporting the development of compact, integrated traveling-wave parametric amplifiers for scalable superconducting readout electronics.

\begin{acknowledgments} 
The device used in this work was fabricated in Myfab Chalmers, a micro- and nanofabrication laboratory. This work was supported by the Knut and Alice Wallenberg Foundation via the Wallenberg Centre for Quantum Technology (WACQT). S.~Gasparinetti acknowledges funding from the European Research Council via Grant No.~101041744 ESQuAT. L.~Hektor and T.~Descamps acknowledge funding from the European Union via Grant No.~101135240 JOGATE. A.~Giachero acknowledges funding from the European Union via the DARTWARS project (H2020-MSCA Grant No.~101027746) and from the Italian quantum technology programs NQSTI (PNRR MUR Grant No.~PE0000023) and ICSC (PNRR MUR Grant No.~CN00000013). We thank Prof.~Serguei Cherednichenko at the Terahertz and Millimetre Wave Laboratory, Chalmers University of Technology, for teaching us how to use the 4~K probe station. We also thank Nils Johan Engelsen, Awse Salha, and Zheshu Xie for photographs and pictures of our devices.

External interest disclosure: L.H., R.R., and S.G. are co-founders and equity holders in Sweden Quantum AB. R.R. is co-founder and equity holder in Scalinq AB.
\end{acknowledgments}

\appendix

\makeatletter
\newcommand{\publishappendix}[1]{\expandafter\let\csname pubapp@#1\endcsname\@empty}
\newcommand{\appendixpart}[2]{%
  \section{#2}\label{app:#1}%
  \IfFileExists{appendices/#1.tex}{%
    \ifoverleafpreview
      \@ifundefined{pubapp@#1}{\appendixplaceholder}{\input{appendices/#1}}%
    \else
      \input{appendices/#1}%
    \fi
  }{\appendixplaceholder}%
}
\makeatother
\newcommand{\appendixplaceholder}{\textit{In preparation.}\par}

\publishappendix{fabrication}
\publishappendix{probestation}
\publishappendix{materials}
\publishappendix{atl_fit}
\publishappendix{bloch_dispersion}
\publishappendix{nonlinearity}
\publishappendix{parameters}
\publishappendix{wiring}
\publishappendix{power_calibration}
\publishappendix{added_noise_measurement}
\publishappendix{dielectric_loss}

\appendixpart{fabrication}{Fabrication}
\appendixpart{probestation}{Cryogenic probe station}
\appendixpart{materials}{Temperature dependence of the kinetic inductance}
\appendixpart{atl_fit}{Fit of the uniform lines}
\appendixpart{bloch_dispersion}{Finger inductance and linear phase matching}
\appendixpart{nonlinearity}{Kinetic-inductance nonlinearity}
\appendixpart{parameters}{Parameters of the TWPA}
\appendixpart{wiring}{Measurement setup at 10~mK}
\appendixpart{power_calibration}{Input-line attenuation and thermal occupation}
\appendixpart{added_noise_measurement}{Measuring added noise with a VNA}
\appendixpart{dielectric_loss}{Dielectric loss of the \texorpdfstring{SiN$_x$}{SiNx} film}

\FloatBarrier 

\bibliography{references}

\end{document}